\documentclass[11pt]{article}

\usepackage[preprint]{acl}
\usepackage{times}
\usepackage{latexsym}
\usepackage[table]{xcolor}
\usepackage{booktabs}
\usepackage{graphicx}
\usepackage{booktabs}
\usepackage[table]{xcolor}
\usepackage{colortbl}
\usepackage{graphicx}
\usepackage{xurl}
\definecolor{headerblue}{HTML}{DCEAF7}
\definecolor{subheaderblue}{HTML}{EDF4FA}
\definecolor{frozenblue}{HTML}{EAF2F8}
\definecolor{sequenceyellow}{HTML}{FFF4CC}
\definecolor{hybridgreen}{HTML}{E3F3E6}
\definecolor{ftorange}{HTML}{FCE8D5}
\definecolor{bestgreen}{HTML}{C6E8CC}
\definecolor{borderblue}{HTML}{7896B2}
\usepackage{amsmath}
\newcommand{\best}[1]{\cellcolor{bestgreen}\textbf{#1}}
\definecolor{headerblue}{HTML}{DCE6F1}
\definecolor{reprblue}{HTML}{EAF2F8}
\definecolor{hybridgreen}{HTML}{E8F5E9}
\definecolor{ftorange}{HTML}{FCE4D6}
\definecolor{borderblue}{HTML}{5B7FA3}
\usepackage{xcolor}
\usepackage{colortbl}
\definecolor{sharedbg}{HTML}{E8F5E9}
\definecolor{diffbg}{HTML}{FDECEA}
\definecolor{headbg}{HTML}{E3EAF5}
\definecolor{gainpos}{HTML}{1B7F3B}
\definecolor{gainneg}{HTML}{B3261E}
\definecolor{ctgbg}{HTML}{FFF6E0}
\definecolor{notebg}{HTML}{F2F2F2}
\definecolor{newbg}{HTML}{EEF4FB}
\definecolor{newbg}{HTML}{EEF4FB}
\definecolor{sharedbg}{HTML}{E8F5E9}
\definecolor{diffbg}{HTML}{FDECEA}
\definecolor{headbg}{HTML}{E3EAF5}
\definecolor{gainpos}{HTML}{1B7F3B}
\definecolor{gainneg}{HTML}{B3261E}
\definecolor{ctgbg}{HTML}{FFF6E0}
\definecolor{notebg}{HTML}{F2F2F2}
\usepackage[T1]{fontenc}

\usepackage[utf8]{inputenc}

\usepackage{microtype}

\usepackage{inconsolata}

\usepackage{graphicx}

\title{Task Adaptation Preferentially Improves Shared Regulatory-Effect
Prediction in Genomic Language Models}

\author{
  Nirjhor Datta\textsuperscript{1,2} \quad
  Adnan Arefeen\textsuperscript{3} \quad
  Swakkhar Shatabda\textsuperscript{2} \quad
  M Sohel Rahman\textsuperscript{1} \\[0.4em]
  \textsuperscript{1}Department of CSE, Bangladesh University of Engineering and Technology, Dhaka, Bangladesh \\
   \textsuperscript{2}Department of CSE, BRAC University, Dhaka, Bangladesh\\
  \textsuperscript{3}Department of ECE, North South University, Dhaka, Bangladesh 
}

\begin{document}
\maketitle
\begin{abstract}
Task adaptation often improves genomic language models (gLMs), but aggregate
benchmark gains do not reveal which biological predictive capabilities
improve. We evaluate DNABERT-2 and NT-100M through a progressively stricter
hierarchy: sequence classification, quantitative enhancer activity,
experimentally measured sequence perturbations, and regulatory effects shared
across cellular contexts versus those that differ between them. We compare
adaptation with sequence-only models and strong frozen controls incorporating
reverse-complement averaging, multilayer representations, nonlinear readouts,
and explicit $k$-mer features. Under a matched DeepSTARR protocol, full
adaptation improves Pearson correlation from $.542$ to $.677$ for developmental
enhancers and from $.609$ to $.773$ for housekeeping enhancers relative to the
strongest frozen hybrid. Adaptation also improves prediction of measured
Drosophila and human mutation effects, including effects centered within the
same parent enhancer, although gains vary across backbones and targets. Most
notably, across all six backbone seed combinations, adaptation provides a
larger gain for mutation effects shared between HepG2 and K562 than for their
cell-specific difference. Clustered analyses strongly support this asymmetry
for DNABERT-2, while NT-100M reproduces its direction with weaker inferential
support. The asymmetry persists when each cell type is adapted separately, and it replicates in two further backbones, GENERATOR-v2 and HyenaDNA. These findings show that adaptation adds biologically relevant
predictive value beyond stronger frozen representations, but its benefit is
concentrated in regulatory effects shared across cellular contexts;
context-specific effect prediction remains substantially more difficult.
\end{abstract}

\section{Introduction}
\label{sec:introduction}

Genomic language models (gLMs) learn DNA representations from large unlabeled
sequence collections and transfer them to functional prediction tasks.
DNABERT, Nucleotide Transformer (NT), DNABERT-2, HyenaDNA, and Caduceus span
different architectures, tokenizations, pretraining corpora, and sequence
lengths
\citep{ji2021dnabert,dalla2025nucleotide,zhou2024dnabert,nguyen2023hyenadna}.
Their downstream use generally follows one of two strategies: freezing the
pretrained encoder and learning a small predictor, or adapting the encoder to
the labeled task. Although adaptation often improves performance, the
capability responsible for this improvement remains unclear. The gain could
reflect better extraction of information already present in the frozen model,
greater sensitivity to sequence composition, or improved prediction of
biologically meaningful sequence effects.

Existing evaluations do not fully distinguish these possibilities. GUE
benchmarks gLMs across diverse sequence-classification tasks
\citep{zhou2024dnabert}, while BEND evaluates frozen representations on
biologically motivated human-genome tasks and finds substantial variation
across endpoints \citep{marin2024bend}. DART-Eval evaluates motif sensitivity,
regulatory activity, cell-type specificity, and variant effects under
zero-shot, probing, and fine-tuning settings, showing that gLMs do not
uniformly outperform specialized sequence models
\citep{patel2024dart}. \citet{tang2025evaluating} similarly find that pretrained gLM representations offer limited advantages over carefully tuned supervised models trained from one-hot sequences on human regulatory data, including lentiMPRA activity. These studies ask \emph{whether} gLMs or fine-tuning outperform strong baselines; they do not ask \emph{which part} of the regulatory signal fine-tuning improves. Complementary sequence-to-function models such as
DeepSEA, Enformer, and DeepSTARR directly predict chromatin or regulatory
activity
\citep{zhou2015predicting,avsec2021effective,de2022deepstarr}.
DeepSTARR further demonstrates the importance of motif identity, flanking
sequence, and motif syntax for enhancer activity
\citep{de2022deepstarr}.

These studies establish biologically meaningful evaluation settings, but
leave a more specific question unresolved: \emph{what does task adaptation
improve beyond strong frozen and sequence-based alternatives?} Higher activity
prediction alone does not show that a model can predict the consequence of a
sequence change. Similarly, performance on individual cellular assays does
not reveal whether adaptation improves regulatory effects shared across
contexts or the differential effects that distinguish them.

We investigate this question through a progressively stricter evidence
hierarchy: broad sequence classification, quantitative enhancer activity,
experimentally measured wild-type mutant effects, and decomposition of those
effects across cellular contexts. We evaluate two independently pretrained
backbones, DNABERT-2 and NT-100M, and ask:

\begin{itemize}
    \item \textbf{RQ1: Does task adaptation add predictive value beyond strong
    frozen and sequence-based alternatives?} We compare full adaptation with
    sequence-only predictors and frozen controls using reverse-complement
    averaging, multilayer features, nonlinear decoders, and explicit
    $k$-mer features.

    \item \textbf{RQ2: Does this advantage extend to experimentally measured
    sequence effects?} We evaluate wild-type mutant changes and separately
    examine mutation effects within the same parent enhancer.

    \item \textbf{RQ3: Does adaptation preferentially improve regulatory
    effects shared across cellular contexts or their cell-specific
    difference?} We decompose paired HepG2 and K562 mutation effects into
    shared and differential components.
\end{itemize}

Across both backbones, adaptation improves quantitative enhancer-activity and
measured mutation-effect prediction beyond the strongest frozen hybrid,
although the magnitude varies by backbone and target. The benefit persists
after within-parent centering, indicating that it is not explained solely by
differences among enhancer backgrounds. Most notably, adaptation gains are
consistently larger for effects shared between HepG2 and K562 than for their
cell-specific difference. This direction holds across all backbone seed
combinations, with stronger statistical support for DNABERT-2 than NT-100M.

Our results therefore refine the common conclusion that fine-tuning improves
gLMs: adaptation provides additional predictive value for measured regulatory
perturbations, but does not improve every biological component equally. In
the evaluated assays, its advantage is concentrated in regulatory effects
shared across cellular contexts, while context-specific prediction remains a
substantially harder problem.
\section{Methods}
\label{sec:methods}

\subsection{Study design}

\begin{figure*}[t]
  \centering
  \includegraphics[width=\textwidth]{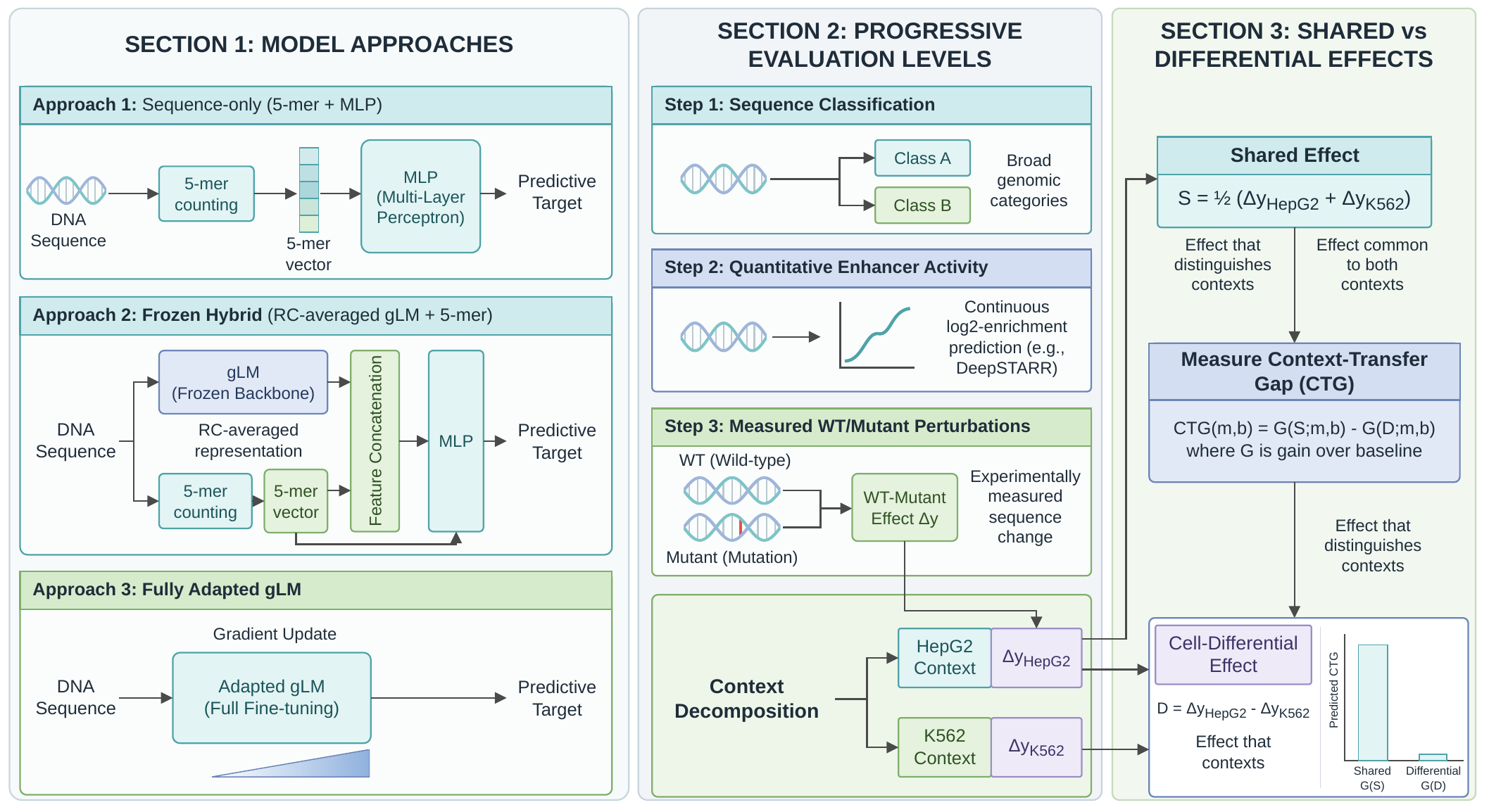}
  \caption{\textbf{Overview of the proposed research.}}
 
   \label{fig:framework}
\end{figure*}

We ask what predictive capability genomic language models (gLMs) acquire
through task adaptation. Our evaluation proceeds from broad sequence
classification to quantitative enhancer activity, experimentally measured
sequence perturbations, and shared versus context-specific perturbation
effects. At each level, adapted models are compared with sequence-only
predictors and increasingly strong frozen controls. Model and hyperparameter
selection use only the corresponding training and validation partitions;
test data and external perturbation measurements are never used for
selection. The controlled biological analyses use two independently
pretrained backbones, DNABERT-2 and NT-100M. The human shared-versus-differential analysis is additionally repeated with GENERATOR-v2 and HyenaDNA. Additional implementation and
audit details are provided in Appendix~\ref{app:methods}. The overall framework is presented at Figure \ref{fig:framework}.

\subsection{Datasets and evaluation protocol}

\paragraph{Classification benchmarks.}
We use Genomic Benchmark and Nucleotide Transformer Benchmark to examine the
broad relationship between frozen and adapted performance across conventional
genomic classification tasks. We retain their task definitions, metrics, and
data partitions. Because the reference fine-tuning results were not always
produced under a fully matched protocol, this analysis is treated as
exploratory and is not used to select configurations for the biological
experiments.

\paragraph{Drosophila enhancer activity and perturbations.}
We use DeepSTARR \citep{de2022deepstarr}, retaining its official
training, validation, and test sets of 402,296, 40,570, and 41,186 sequences.
Developmental and housekeeping log$_2$-enrichment are predicted jointly.
Configurations and checkpoints are selected by mean validation Pearson
correlation across the two targets and evaluated once on the official test
set. We then evaluate the selected models on the associated experimentally
measured wild-type mutant pairs. These perturbation measurements are not
used for training, feature construction, checkpoint selection, or
hyperparameter tuning.

\paragraph{Human regulatory activity and perturbations.}
We use paired HepG2 and K562 reporter-assay activity and saturation-mutagenesis
measurements. Activity measurements and fold assignments are from \citet{agarwal2025massively}, and saturation-mutagenesis measurements from \citet{siraj2026functional}. After adapter removal, models receive the
200-bp genomic inserts. Chromosomes 8--9 and 10--11 define validation and test
sets, respectively; the remaining eligible chromosomes form the training
set. To isolate the external perturbation evaluation, we remove activity
sequences near measured perturbation loci, sequences sharing an exact 31-mer
with an external parent on either strand, and exact or reverse-complement
duplicates crossing partitions. Full filtering rules and audits are given in
Appendix~\ref{app:data-audit}.

\subsection{Models and comparison hierarchy}

We evaluate DNABERT-2 \citep{zhou2024dnabert} and NT-100M
\citep{dalla2025nucleotide} with their released tokenizers and fixed
checkpoint revisions. The comparison hierarchy is designed to test whether
adaptation gains can be recovered without updating the pretrained encoder.

The \emph{sequence-only} control uses normalized directional 5-mer
frequencies followed by an MLP. The \emph{frozen anchor} mean-pools a fixed
pretrained layer and trains only the predictor. For the
\emph{reverse-complement} control, representations are averaged across the
two orientations,
\begin{equation}
\mathbf h_{\mathrm{RC}}(x)=
\frac{1}{2}\left[h(x) + h(\mathrm{RC}(x))\right].
\end{equation}
The \emph{multilayer} control concatenates a fixed neighborhood of pretrained
layers. Our strongest primary frozen comparator, the \emph{hybrid}, combines
the reverse-complement-averaged multilayer representation with normalized
5-mer frequencies and an MLP. All feature transformations are fitted on the
training set only. Linear readouts, 4-mer features, alternative layers, and
multi-layer evidence scaling (MLES) are reported as supplementary controls.
\paragraph{Additional backbones.} To test whether the human shared-versus-differential result depends on the backbone, we repeat that analysis with two architecturally different models: GENERATOR-v2 \citep{wu2025generator}, a 1.2B-parameter causal transformer adapted with LoRA, and HyenaDNA \citep{nguyen2023hyenadna}, a long-convolution model adapted with full fine-tuning. Both use the same data, splits, endpoints, and frozen RC + 5-mer hybrid comparator (Appendix~\ref{app:backbones}).
\subsection{Task adaptation}

For each backbone, the full encoder and a joint two-output regression head are
optimized on the activity-training data. The head operates on the mean-pooled
final-layer representation. Targets are standardized using training-set
statistics, and unavailable target values are masked from the mean-squared
error loss. Human models train for three epochs and \textit{Drosophila} models for up to 10 epochs with early stopping (patience 3), and the checkpoint maximizing
mean validation Pearson correlation across available targets is selected.
Human models and the \textit{Drosophila} replication seeds use BF16 mixed precision; the initial DeepSTARR runs use FP32. The biological perturbation analyses
are repeated with three random seeds; every seed is selected independently
using validation activity alone. The matched DeepSTARR activity comparison is
reported as a controlled single-seed baseline, whereas claims about
perturbation effects use the three-seed analyses.
\paragraph{Single-cell-type control.} Joint training on both cell types could itself favor features shared between them. To separate the effect of adaptation from that of joint training, we also fine-tune DNABERT-2 separately on HepG2 only and on K562 only, with identical data, splits, and protocol, using a one-output head and only the rows labeled for that cell type. Shared and differential endpoints are then constructed from the two independently adapted encoders (Appendix~\ref{app:singlecell}).
\subsection{Perturbation-effect endpoints}

For mutation $i$ and cellular context $c$, the predicted effect is the
difference between mutant and parent activity predictions:
\begin{equation}
\widehat{\Delta y}_{i,c}=
\hat f_c(x_i^{\mathrm{mut}})-\hat f_c(x_i^{\mathrm{parent}}).
\end{equation}
No perturbation label is used to calibrate these differences. Because raw
effects may also capture variation among globally strong and weak parent
enhancers, we additionally center observed and predicted effects within each
parent $p$:
\begin{equation}
\widetilde{\Delta y}_{i,c}=\Delta y_{i,c}
-|I_p|^{-1}\sum_{j\in I_p}\Delta y_{j,c}.
\end{equation}
This within-parent endpoint tests whether a model distinguishes mutations in
the same enhancer background. It is an evaluation diagnostic, not a
deployable predictor.

For human constructs measured in both cell types, we define shared and
differential effects as
\begin{align}
S_i &= \tfrac{1}{2}\left(\Delta y_{i,\mathrm{HepG2}} + \Delta y_{i,\mathrm{K562}}\right),\\
D_i &= \Delta y_{i,\mathrm{HepG2}} - \Delta y_{i,\mathrm{K562}}.
\end{align}

Predicted endpoints are constructed identically from model outputs, using the
same paired constructs. For adapted model $m$, comparator $b$, and endpoint
$E$, the gain is $G(E;m,b)=r(\hat E_m,E)-r(\hat E_b,E)$, where $r$ is Pearson
correlation. We define the context-transfer gap as
\begin{equation}
\operatorname{CTG}(m,b)=G(S;m,b)-G(D;m,b).
\end{equation}
A positive CTG means that adaptation adds more predictive value for the
shared effect than for the cell-type difference; it does not by itself imply
a causal biological mechanism.

\subsection{Metrics and statistical inference}

Pearson correlation is the primary metric; Spearman correlation, RMSE, and
MAE are secondary metrics where applicable. Model comparisons are paired on
identical observations. For perturbation endpoints,we construct 2,000 percentile bootstrap replicates (5,000 for GENERATOR-v2) clustered by genomic locus, keeping related
mutations, overlapping constructs, and paired cell measurements together.
Each replicate recomputes correlations, paired gains, and CTG. The primary
comparison is adaptation versus the frozen hybrid; sequence-only and other
frozen comparators provide robustness analyses. Confidence intervals are
pointwise and are not multiplicity-adjusted. Seed variability is reported
separately from the locus bootstrap. Because shared and differential effects
may have different noise ceilings, CTG is interpreted as a predictive
asymmetry rather than evidence that gLMs do or do not encode a particular
molecular mechanism.
\section{Results}
\label{sec:results}

We organize the results around three questions. \textbf{RQ1} asks when
frozen genomic representations are sufficient and when supervised adaptation
is required. \textbf{RQ2} asks whether adaptation improves prediction of
measured sequence-perturbation effects beyond sequence-only and frozen-model
controls. \textbf{RQ3} asks whether any adaptation advantage is distributed
equally across regulatory effects, or is preferentially associated with effects
shared between cellular contexts.

\subsection{RQ1: Frozen sufficiency depends on the biological endpoint}
\label{sec:results-rq1}

\paragraph{Broad classification benchmarks.}
We first compare the frozen representation settings across biological task
families. For each setting, we select its best available pooling and classifier
variant within each dataset--backbone pair and then macro-average across the
available pairs in that family. Table~\ref{tab:setting-family-average} retains
the benchmark distinction because Genomic Benchmark reports accuracy, whereas
NT Benchmark uses task-specific primary scores. Published fine-tuned/reference
results are averaged over the same available pairs. Because these references
were not always obtained under matched training protocols, this analysis is
descriptive rather than a controlled estimate of the effect of fine-tuning.

\begin{table*}[t]
\centering
\scriptsize
\caption{\textbf{Setting-wise performance across biological task families.}
Values are macro-averages over available dataset--backbone pairs. A--F modify
frozen representations; G--I combine representations with explicit sequence
features; FT is the corresponding published fine-tuned/reference average.
Metrics are comparable within columns, not across benchmark suites.}
\label{tab:setting-family-average}
\setlength{\tabcolsep}{3.6pt}
\renewcommand{\arraystretch}{1.12}
\resizebox{\textwidth}{!}{%
\begin{tabular}{lcccc|cccc}
\toprule

\rowcolor{headerblue}
&
\multicolumn{4}{c|}{\textbf{Genomic Benchmark: accuracy}} &
\multicolumn{4}{c}{\textbf{NT Benchmark: primary score}} \\

\rowcolor{headerblue}
\textbf{Setting} &
\textbf{Enhancer} &
\textbf{Promoter} &
\textbf{Chromatin/reg.} &
\textbf{Broad identity} &
\textbf{Enhancer} &
\textbf{Promoter} &
\textbf{Histone} &
\textbf{Splice} \\
\midrule

\rowcolor{frozenblue}
A: Anchor
& 75.33 & 85.30 & 66.95 & 91.70
& 63.35 & 94.45 & 56.70 & 76.80 \\

\rowcolor{subheaderblue}
B: RC average
& 77.30 & 85.09 & 68.25 & 92.18
& 64.81 & 94.99 & 59.00 & 75.34 \\

\rowcolor{frozenblue}
C: Multilayer
& 77.18 & 87.13 & 68.07 & 92.71
& 64.50 & 94.93 & 58.99 & 81.52 \\

\rowcolor{subheaderblue}
D: RC + multilayer
& 79.54 & 88.22 & \best{69.37} & 92.93
& 66.32 & 95.48 & 60.69 & 76.29 \\

\rowcolor{frozenblue}
E: Residual
& 77.14 & 87.23 & 68.25 & 92.82
& 64.85 & 94.93 & 58.70 & 78.63 \\

\rowcolor{subheaderblue}
F: RC + residual
& 79.78 & 88.28 & 69.16 & 93.02
& 66.73 & 95.47 & 60.59 & 77.02 \\

\midrule

\rowcolor{hybridgreen}
G: F + global $k$-mers
& \best{80.49} & \best{90.81} & 67.52 & \best{93.94}
& \best{68.64} & \best{95.61} & \best{61.77} & 77.50 \\

\rowcolor{white}
H: A + global $k$-mers
& 77.70 & 88.81 & 67.67 & 92.83
& 65.19 & 95.08 & 59.48 & 77.23 \\

\rowcolor{hybridgreen}
I: F + positional $k$-mers
& 78.84 & 88.27 & -- & 92.62
& 66.48 & 95.58 & 61.12 & \best{83.04} \\

\midrule

\rowcolor{ftorange}
\textbf{Fine-tuned/reference}
& \textbf{82.35} & \textbf{95.37} & \textbf{85.33} & \textbf{94.98}
& \textbf{69.78} & \textbf{96.37} & \textbf{70.91} & \textbf{97.94} \\

\bottomrule
\end{tabular}%
}
\end{table*}

The results show that frozen sufficiency is endpoint dependent rather than a
universal property of a backbone. Global $k$-mer fusion (G) was the strongest
frozen setting for six of the eight task families, including enhancer,
promoter, histone, and broad sequence-identity prediction. Positional
$k$-mers (I) were most useful for splice prediction, improving the NT average
from 76.80 for the anchor to 83.04. Reverse-complement and multilayer
aggregation also provided gains without explicit sequence features, with D
giving the strongest frozen chromatin/regulatory average.

The remaining distance to the fine-tuned references varied sharply by
endpoint. Frozen settings approached the reference averages for broad identity
(93.94 versus 94.98), NT promoters (95.61 versus 96.37), and NT enhancers
(68.64 versus 69.78). Larger differences remained for Genomic
chromatin/regulatory tasks (69.37 versus 85.33), NT histone prediction
(61.77 versus 70.91), and especially NT splice prediction (83.04 versus
97.94). Thus, stronger representation extraction and explicit sequence
features recover much of the signal for some task families but do not remove
the adaptation gap for more demanding biological endpoints.

\paragraph{Controlled quantitative enhancer prediction.}
We next tested whether the same conclusion holds under a matched quantitative
protocol using the official DeepSTARR sequences, targets, and
train--validation--test splits. All frozen and sequence-based configurations
were selected on validation data and evaluated once on the held-out test set.
We additionally trained the DeepSTARR CNN architecture from scratch on the same
split to provide a specialized sequence-model baseline.

\begin{table}[t]
\centering
\small
\caption{\textbf{Matched DeepSTARR test performance.}
Pearson correlation is reported for developmental (Dev) and housekeeping (Hk)
enhancer activity. The CNN result is mean $\pm$ standard deviation over three
seeds; DNABERT-2 adaptation is a validation-selected single-seed run.}
\label{tab:deepstarr}
\setlength{\tabcolsep}{4.5pt}
\renewcommand{\arraystretch}{1.12}
\begin{tabular}{lcc}
\toprule

\rowcolor{headerblue}
\textbf{Method} & \textbf{Dev} & \textbf{Hk} \\
\midrule

\rowcolor{frozenblue}
Frozen anchor
& .425 & .459 \\

\rowcolor{frozenblue}
Frozen RC + multilayer
& .495 & .559 \\

\rowcolor{sequenceyellow}
Sequence-only 5-mer
& .516 & .549 \\

\rowcolor{hybridgreen}
Frozen RC/multilayer + 5-mer
& .542 & .609 \\

\rowcolor{sequenceyellow}
DeepSTARR CNN, scratch
& $.651\pm.001$ & $.735\pm.001$ \\

\rowcolor{ftorange}
DNABERT-2 full adaptation
& \best{.677} & \best{.773} \\

\bottomrule
\end{tabular}
\end{table}
\paragraph{Adaptation also exceeds a specialized CNN trained from scratch.}
To determine whether the adaptation advantage merely reflected comparisons
against lightweight sequence models, we trained the DeepSTARR CNN architecture
from scratch using the same official sequence splits. Across three seeds, the
CNN obtained Pearson correlations of $.651\pm.001$ for developmental activity
and $.735\pm.001$ for housekeeping activity. Fully adapted DNABERT-2 obtained
.677 and .773, respectively, exceeding the CNN by .026 and .039
(Table~\ref{tab:deepstarr}). This comparison indicates that the advantage
of task adaptation is not restricted to comparisons with linear or
$k$-mer-based predictors. Because the adapted DNABERT-2 result is currently
single-seed, we treat this as a controlled performance comparison rather than
a formal test of between-training-run significance.

\subsection{RQ2: Adaptation transfers to measured perturbation effects, but not uniformly}
\label{sec:results-rq2}

High activity correlation does not imply that a model predicts the effect of
changing a sequence. We therefore evaluated wild-type mutant differences on
measured Drosophila perturbations, using parent-clustered inference and three
seeds for both DNABERT-2 and NT100M. We compared full adaptation with an anchor
MLP, a sequence-only 5-mer MLP, and a reverse-complement frozen-representation
plus 5-mer MLP. In addition to raw effects, we evaluated within-parent effects
after removing each parent enhancer's observed mean; the latter is an
evaluation diagnostic rather than a deployable predictor.

\begin{table*}[t]
\centering
\small
\caption{\textbf{Measured Drosophila perturbation effects.}
Entries are mean Pearson correlation across three seeds.
``Hybrid'' combines RC-averaged frozen representations with 5-mer features.
The best result for each backbone target pair and evaluation mode is
highlighted in dark green.}
\label{tab:drosophila-effects}
\setlength{\tabcolsep}{5pt}
\renewcommand{\arraystretch}{1.13}

\begin{tabular}{llrrrr|rrrr}
\toprule

\rowcolor{headerblue}
& &
\multicolumn{4}{c|}{\textbf{Raw effect}} &
\multicolumn{4}{c}{\textbf{Within-parent effect}} \\

\rowcolor{subheaderblue}
\textbf{Backbone} &
\textbf{Target} &
\cellcolor{frozenblue}\textbf{Anchor} &
\cellcolor{sequenceyellow}\textbf{Seq.} &
\cellcolor{hybridgreen}\textbf{Hybrid} &
\cellcolor{ftorange}\textbf{Adapted} &
\cellcolor{frozenblue}\textbf{Anchor} &
\cellcolor{sequenceyellow}\textbf{Seq.} &
\cellcolor{hybridgreen}\textbf{Hybrid} &
\cellcolor{ftorange}\textbf{Adapted} \\
\midrule

DNABERT-2 & Dev &
\cellcolor{frozenblue}.285 &
\cellcolor{sequenceyellow}.472 &
\cellcolor{hybridgreen}.472 &
\best{.536} &
\cellcolor{frozenblue}.403 &
\cellcolor{sequenceyellow}.578 &
\cellcolor{hybridgreen}.577 &
\best{.626} \\

\rowcolor{subheaderblue}
DNABERT-2 & Hk &
\cellcolor{frozenblue}.423 &
\cellcolor{sequenceyellow}.505 &
\cellcolor{hybridgreen}.525 &
\best{.625} &
\cellcolor{frozenblue}.472 &
\cellcolor{sequenceyellow}.562 &
\cellcolor{hybridgreen}.579 &
\best{.659} \\

\midrule

NT100M & Dev &
\cellcolor{frozenblue}.276 &
\cellcolor{sequenceyellow}.472 &
\cellcolor{hybridgreen}.469 &
\best{.481} &
\cellcolor{frozenblue}.375 &
\cellcolor{sequenceyellow}.578 &
\cellcolor{hybridgreen}.576 &
\best{.592} \\

\rowcolor{subheaderblue}
NT100M & Hk &
\cellcolor{frozenblue}.402 &
\cellcolor{sequenceyellow}.505 &
\cellcolor{hybridgreen}.518 &
\best{.641} &
\cellcolor{frozenblue}.437 &
\cellcolor{sequenceyellow}.562 &
\cellcolor{hybridgreen}.576 &
\best{.666} \\

\bottomrule
\end{tabular}
\end{table*}

For DNABERT-2, adaptation consistently improved measured-effect prediction.
On raw effects, it reached .536 for Dev and .625 for Hk, compared with
.472/.505 for the sequence model and .472/.525 for the hybrid. Parent-clustered
paired comparisons against the hybrid gave mean Pearson improvements of .064
for Dev and .100 for Hk; every seed-specific 95\% interval was above zero.
The advantage persisted within parent enhancers: adapted correlations were
.626 and .659, compared with .577 and .579 for the hybrid. The corresponding
mean paired improvements were .049 and .080, again with all seed-specific
intervals above zero. This shows that the gain is not explained only by
predicting which parent enhancers have higher average activity.

NT100M provided an important boundary condition. Adaptation substantially
improved Hk effects, reaching .641 on raw and .666 within parent, compared
with .518 and .576 for the hybrid. The paired improvements over the hybrid
were .123 and .090, with positive intervals in all three seeds. For Dev,
however, adapted NT100M reached only .481 raw and .592 within parent, close to
the sequence-only (.472/.578) and hybrid (.469/.576) controls. The
seed-specific intervals were not consistently above zero. Adaptation therefore
transfers to measured perturbation effects, but its benefit depends jointly on
the backbone and regulatory target.

We next tested whether the gain was concentrated in particular mutation
contexts. Differences between flank and individual-motif mutations, and
between longer and shorter flank changes, all had clustered intervals crossing
zero for both targets. These analyses do not support a simple claim that the
adaptation advantage arises specifically from flank length or from one coarse
mutation category. The robust finding is improved quantitative ranking within
parent enhancers, not a unique motif-class mechanism.

\paragraph{Independent human MPRA effects.}
We then evaluated the same question on human MPRA perturbations in HepG2 and
K562 using three seeds (Table~\ref{tab:human-effects}). DNABERT-2 adaptation
improved mutation-effect correlation to $.305\pm.008$ in HepG2 and
$.348\pm.004$ in K562, compared with $.247\pm.004$ and $.290\pm.001$ for the
frozen hybrid and $.242\pm.003$ and $.270\pm.003$ for the sequence-only model.
The improvement over the hybrid was positive with locus-clustered intervals in
all three seeds for both cell types.

For NT100M, the adapted model reached $.249\pm.004$ in HepG2 and
$.279\pm.001$ in K562, compared with $.232\pm.004$ and $.269\pm.005$ for the
hybrid. These gains were smaller and their seed-specific clustered intervals
often crossed zero. The sequence-only model was similarly competitive
($.242\pm.003$ and $.270\pm.003$). Hence, the independent human assay
reproduces the strong DNABERT-2 effect but also confirms that adaptation is not
uniformly superior for every backbone.

\begin{table*}[t]
\centering
\small
\caption{\textbf{Human MPRA mutation-effect prediction across three seeds.}
Values are mean Pearson correlation $\pm$ standard deviation. The best result
for each backbone cell pair is highlighted in dark green.}
\label{tab:human-effects}
\setlength{\tabcolsep}{8pt}
\renewcommand{\arraystretch}{1.13}

\begin{tabular}{llccc}
\toprule

\rowcolor{headerblue}
\textbf{Backbone} &
\textbf{Cell} &
\cellcolor{sequenceyellow}\textbf{Sequence} &
\cellcolor{hybridgreen}\textbf{Hybrid} &
\cellcolor{ftorange}\textbf{Adapted} \\
\midrule

DNABERT-2 & HepG2 &
\cellcolor{sequenceyellow}$.242\pm.003$ &
\cellcolor{hybridgreen}$.247\pm.004$ &
\best{$.305\pm.008$} \\

\rowcolor{subheaderblue}
DNABERT-2 & K562 &
\cellcolor{sequenceyellow}$.270\pm.003$ &
\cellcolor{hybridgreen}$.290\pm.001$ &
\best{$.348\pm.004$} \\

\midrule

NT100M & HepG2 &
\cellcolor{sequenceyellow}$.242\pm.003$ &
\cellcolor{hybridgreen}$.232\pm.004$ &
\best{$.249\pm.004$} \\

\rowcolor{subheaderblue}
NT100M & K562 &
\cellcolor{sequenceyellow}$.270\pm.003$ &
\cellcolor{hybridgreen}$.269\pm.005$ &
\best{$.279\pm.001$} \\

\bottomrule
\end{tabular}
\end{table*}

Together, the Drosophila and human experiments answer RQ2 with a qualified
yes. Task adaptation can improve measured regulatory-effect prediction beyond
both explicit sequence features and nonlinear frozen-model readouts, most
consistently for DNABERT-2 and for the Hk Drosophila target. The weaker NT100M
results prevent a universal claim and motivate asking which component of the
regulatory response is actually improved.

\subsection{RQ3: Adaptation preferentially improves shared regulatory effects}
\label{sec:results-rq3}

We decomposed each human perturbation into a shared component,
$S=(\Delta y_{\mathrm{HepG2}}+\Delta y_{\mathrm{K562}})/2$, and a
cell-difference component,
$D=\Delta y_{\mathrm{HepG2}}-\Delta y_{\mathrm{K562}}$. For an adapted model
$m$ and baseline $b$, we defined the context-transfer gap
\begin{equation}
\mathrm{CTG}(m,b)=
\big[r_m(S)-r_b(S)\big]-\big[r_m(D)-r_b(D)\big].
\end{equation}
A positive CTG means that adaptation adds more predictive correlation for the
shared response than for the cell-type difference.

The decomposition revealed a sharper and more reproducible pattern than the
raw endpoint comparison. Relative to the RC-frozen plus 5-mer hybrid,
DNABERT-2 had a mean raw CTG of .0696 across three seeds; every seed was
positive, the minimum was .0536, and every direct locus-clustered 95\%
interval lay above zero. NT100M also had a positive mean CTG (.0396; minimum
.0239; three of three seeds positive), although one direct interval crossed
zero. The direction persisted after parent centering: CTG was .0646 for
DNABERT-2 and .0416 for NT100M, positive in every seed, with all clustered
intervals above zero.

The source of the gap was not merely a larger positive gain on every endpoint.
For DNABERT-2, the adapted model improved the shared endpoint over the hybrid
by approximately .058--.071 across seeds, whereas its change on the difference
endpoint ranged from slightly positive to negative. For NT100M, shared gains
were small but positive, while prediction of the difference endpoint usually
decreased relative to the hybrid. Indeed, mean cell-difference correlation was
.134 for adapted DNABERT-2 versus .137 for its hybrid, and .110 for adapted
NT100M versus .132 for its hybrid. Thus, adaptation improved the component
common to HepG2 and K562 more reliably than it improved their contrast.
Table~\ref{tab:shared_diff} shows the two endpoints side by side.

\begin{table}[t]
\centering
\small
\setlength{\tabcolsep}{4pt}
\resizebox{\columnwidth}{!}{%
\begin{tabular}{l>{\columncolor{sharedbg}}c>{\columncolor{sharedbg}}c>{\columncolor{diffbg}}c>{\columncolor{diffbg}}c}
\toprule
\rowcolor{headbg}
 & \multicolumn{2}{c}{\cellcolor{headbg}\textbf{Shared ($S$)}} & \multicolumn{2}{c}{\cellcolor{headbg}\textbf{Difference ($D$)}} \\
\cmidrule(lr){2-3}\cmidrule(lr){4-5}
\rowcolor{headbg}
\textbf{Backbone} & $r$: hybrid $\rightarrow$ adapted & Gain & $r$: hybrid $\rightarrow$ adapted & Gain \\
\midrule
DNABERT-2 & .301 $\rightarrow$ .371 & \textcolor{gainpos}{\textbf{+.070}} & .142 $\rightarrow$ .136 & \textcolor{gainneg}{$-$.005} \\
NT-100M   & .280 $\rightarrow$ .299 & \textcolor{gainpos}{\textbf{+.019}} & .135 $\rightarrow$ .108 & \textcolor{gainneg}{$-$.027} \\
\bottomrule
\end{tabular}}
\caption{Shared and cell-difference mutation-effect prediction (seed 42, raw effects). Gains are relative to the frozen RC + 5-mer hybrid. 95\% locus-clustered intervals: DNABERT-2 $S$ [.045, .096], $D$ [$-$.039, .029]; NT-100M $S$ [$-$.002, .038], $D$ [$-$.049, $-$.005].}
\label{tab:shared_diff}
\end{table}
This conclusion was stable to the choice of comparator. Against the
sequence-only model, mean raw CTG was .0946 for DNABERT-2 and .0464 for
NT100M; against the multilayer RC hybrid it was .0828 and .0456, respectively.
By contrast, adding multilayer frozen features to the simpler RC hybrid did not
produce a consistent positive CTG (mean $-.0132$ for DNABERT-2 and $-.0061$
for NT100M). The shared-effect preference is therefore associated with
supervised backbone adaptation rather than with representation concatenation
alone.
\paragraph{The context-transfer gap is not explained solely by endpoint
reliability.}
The cell-difference endpoint was less reliable than the shared endpoint:
SE-based reliability estimates were .491 versus .846 for raw effects and .399
versus .828 after within-parent centering. We therefore corrected the
endpoint-specific correlations for attenuation before recomputing CTG. The corrected gap remained positive for every backbone where it was computed, and for every seed and evaluation mode:
.057--.090 for DNABERT-2, .029--.063 for NT100M, and .109 for the single-seed
GENERATOR-v2 experiment under raw evaluation. Within-parent corrected gaps
were .050--.083, .048--.063, and .116, respectively. Thirteen of fourteen
clustered intervals excluded zero; the exception was raw NT100M seed 44
($[-.004,.061]$), whose within-parent interval was positive
($[.015,.081]$). Thus, the shared-over-differential adaptation advantage is
not explained solely by the lower estimated reliability of the cell-difference
endpoint. Because raw assay replicates were unavailable, this is an SE-based
attenuation diagnostic rather than a direct split-half reliability analysis.
\paragraph{Separate cell-type adaptation.} We adapted DNABERT-2 separately to each cell type (Section~2.4) and built $S$ and $D$ from the two independently adapted encoders (Table~\ref{tab:singlecell}). Single-cell-type adaptation still improved the shared endpoint much more than the difference endpoint: CTG was positive in all six seed--mode combinations, and its locus-clustered interval excluded zero in five of six (the exception was seed 43 within-parent, [$-$.002, .047]). Joint training enlarged the gap by about .03, mainly because single-cell-type adaptation modestly improved the cell-difference endpoint while joint adaptation did not. The preference for shared effects therefore arises from adaptation, and joint training increases it.
\begin{table}[t]
\centering
\small
\setlength{\tabcolsep}{3.5pt}
\resizebox{\columnwidth}{!}{%
\begin{tabular}{llc>{\columncolor{ctgbg}}c>{\columncolor{ctgbg}}c}
\toprule
\rowcolor{headbg}
\textbf{Backbone} & \textbf{Architecture} & \textbf{Seeds} & \textbf{CTG, raw} & \textbf{CTG, within} \\
\midrule
DNABERT-2    & BERT-style        & 3 & \textbf{.070} (.054--.080) & \textbf{.065} (.050--.075) \\
NT-100M      & BERT-style        & 3 & \textbf{.040} (.024--.049) & \textbf{.042} (.035--.048) \\
\rowcolor{newbg}
GENERATOR-v2 & 1.2B causal, LoRA & 1 & \cellcolor{ctgbg}\textbf{.099} & \cellcolor{ctgbg}\textbf{.102} \\
\rowcolor{newbg}
HyenaDNA     & long convolution  & 3 & \cellcolor{ctgbg}\textbf{.100} (.091--.107) & \cellcolor{ctgbg}\textbf{.101} (.092--.106) \\
\bottomrule
\end{tabular}}
\caption{Context-transfer gap across backbones (mean, with per-seed range), relative to each backbone's frozen RC + 5-mer hybrid. Shaded rows are the two additional backbones. Per-seed intervals are in Appendix~\ref{app:perseed}.}
\label{tab:backbones}
\end{table}

\paragraph{Additional backbones.} We repeated the human analysis with GENERATOR-v2 and HyenaDNA (Table~\ref{tab:backbones}). Both showed the same pattern: adaptation substantially improved the shared endpoint but not the cell-difference endpoint, and CTG was positive for every backbone and seed. For HyenaDNA, all three seed-specific intervals excluded zero in both evaluation modes. HyenaDNA's frozen representations were weak (activity $r$ .45--.49, below the 5-mer model alone), so its frozen hybrid is close to the sequence-only baseline; this partly explains the size of its shared-effect gain, but does not affect the asymmetry, which is measured against the same baseline for both endpoints.

\paragraph{Answer to RQ3.}
Across DNABERT-2, NT100M, GENERATOR-v2, and HyenaDNA,
adaptation preferentially improved regulatory effects shared between HepG2 and
K562 rather than their cell-specific difference. The direction persisted
across seeds, within-parent evaluation, alternative baselines, correction for estimated endpoint reliability, and separate single-cell-type adaptation, although joint training enlarged the gap. We interpret this as an empirical
description of where adaptation adds predictive value, not as evidence for a
causal molecular mechanism or for the absence of cell-specific regulatory
information.
\begin{table}[t]
\centering
\small
\setlength{\tabcolsep}{4pt}
\resizebox{\columnwidth}{!}{%
\begin{tabular}{l>{\columncolor{sharedbg}}c>{\columncolor{diffbg}}c>{\columncolor{ctgbg}}c>{\columncolor{ctgbg}}c}
\toprule
\rowcolor{headbg}
\textbf{Adaptation} & \textbf{Gain on $S$} & \textbf{Gain on $D$} & \textbf{CTG, raw} & \textbf{CTG, within} \\
\midrule
Joint (HepG2 + K562) & \textcolor{gainpos}{\textbf{+.066}} & \textcolor{gainneg}{$-$.003} & \textbf{.070} & \textbf{.065} \\
Single cell type     & \textcolor{gainpos}{\textbf{+.059}} & \textcolor{gainpos}{+.018}   & \textbf{.041} & \textbf{.038} \\
\midrule
\rowcolor{notebg}
\textit{Joint $-$ single} & \cellcolor{notebg} & \cellcolor{notebg} & \cellcolor{notebg}\textit{.029} & \cellcolor{notebg}\textit{.026} \\
\bottomrule
\end{tabular}}
\caption{DNABERT-2 adapted jointly versus separately for each cell type. Values are three-seed means of gains over the frozen RC + 5-mer hybrid. Per-seed values and intervals are in Appendix~\ref{app:singlecell}.}
\label{tab:singlecell}
\end{table}


\subsection{Summary of findings}
\label{sec:results-summary}

The experiments form a consistent evidence ladder. Broad classification
results show that frozen gLM representations can be competitive for globally separable tasks,
but remain weaker for several splice and chromatin endpoints. Under a matched
quantitative protocol, DNABERT-2 adaptation clearly improves enhancer-activity
prediction beyond sequence-only and frozen-hybrid controls. This advantage
transfers to measured perturbation effects, especially for DNABERT-2 and the
Drosophila Hk target, and persists within parent enhancers. The human
decomposition then reveals the central biological result: the additional
predictive signal acquired through adaptation is expressed more strongly in
regulatory effects shared across cellular contexts than in their difference. This holds across four backbones and without joint training.
This explains both the value and the limitation of task adaptation without
claiming that fine-tuning universally improves every backbone, target, or form
of context specificity.
\section{Discussion}
\label{sec:discussion}

Our results distinguish three levels of evidence about task adaptation in
genomic language models. First, the exploratory classification benchmarks show
that carefully constructed frozen representations can be competitive on some
tasks, but their adequacy depends on both the biological task and the
backbone. These results motivate adaptation rather than establishing its
effect, because the frozen and published reference scores are not always
obtained under identical protocols. The matched DeepSTARR experiment resolves
this ambiguity: under the same checkpoint, tokenizer, data split, and target
definition, full adaptation substantially outperforms the strongest frozen,
sequence-only, and hybrid alternatives.

Second, this advantage extends beyond predicting absolute regulatory activity.
On measured Drosophila perturbations, adaptation improves prediction of both
raw mutation effects and effects centered within the same parent sequence.
The latter comparison is especially informative because it reduces variation
between parent enhancers and asks whether a model can rank experimentally
measured mutations within a local sequence background. The improvement is
strong and reproducible for DNABERT-2 and for the housekeeping target with
NT100M, although the NT100M developmental result is smaller and less
consistent. Human MPRA measurements provide a second assay and species:
adaptation again improves mutation-effect prediction, with larger gains for
DNABERT-2 than for NT100M. Therefore, the evidence supports a benefit of task
adaptation, but not a claim that every backbone benefits equally.

Third, adaptation does not improve all biological endpoints uniformly. Across
both backbones and all three seeds, its gain is larger for the regulatory
effect shared between cell contexts than for the cell-context difference.
This pattern persists after within-parent centering and across alternative
sequence and hybrid controls. It also persists when each cell type is adapted separately, although joint training enlarges it, and it replicates in two architecturally different backbones, GENERATOR-v2 and HyenaDNA. This is consistent with the limited or inconsistent gains reported in prior benchmarks \citep{patel2024dart,tang2025evaluating}, since cell-type-specific effects remain difficult even after adaptation. One interpretation is that adaptation primarily
makes broadly shared regulatory information more accessible, whereas
context-specific differences remain limited by weaker signal, assay noise, or
information absent from the sequence alone. Our experiments cannot separate
these explanations, so the result should not be interpreted as evidence for a
causal molecular mechanism.

Taken together, the experiments move beyond the binary question of whether
fine-tuning improves a benchmark score. They show where frozen representations
remain useful, demonstrate adaptation gains on directly measured sequence
perturbations, and identify an asymmetry between shared and context-specific
regulatory effects. This asymmetry provides a biologically meaningful
description of what adaptation improves and where sequence-only genomic
language models still fall short.
\section{Conclusion}
\label{sec:conclusion}

We studied not only whether task adaptation improves genomic language models,
but which regulatory signals account for that improvement. Frozen
representations remain useful and can be strengthened by strand-aware,
multilayer, and sequence-derived features, yet controlled experiments show
that these approaches do not fully recover the performance of task-adapted
models. Adaptation improves prediction of measured regulatory perturbations
across Drosophila and human assays, with effects that vary across backbones
and targets. Most notably, its gain is consistently larger for regulatory
effects shared across cellular contexts than for context-specific
differences. Thus, adaptation appears to preferentially expose broadly shared
regulatory signal, while context-dependent regulation remains a central
challenge for sequence-only genomic models.

\section*{Limitations}

Our study has several limitations. First, the controlled
biological experiments primarily examine DNABERT-2 and
NT-100M using Drosophila enhancer assays and human
HepG2/K562 reporter measurements. Although these settings
provide complementary evidence across species and assays,
the findings may not generalize to other genomic
architectures, regulatory elements, cell types, or
long-range regulatory interactions.

Second, the exploratory classification comparisons include
published fine-tuning references obtained under potentially
different training and evaluation protocols. We therefore
do not interpret those comparisons as controlled estimates
of adaptation gains. The matched DeepSTARR experiment
addresses this concern, but its principal adapted-model
comparison uses a single training seed.

Third, the shared and differential regulatory endpoints
have unequal experimental reliability. Although the
shared-effect advantage persists after attenuation
correction, the absence of sufficient raw assay replicates
prevents direct estimation of endpoint-specific noise
ceilings. Consequently, the observed context-transfer gap
does not establish that adaptation preferentially learns
shared biological mechanisms or that pretrained models
lack cell-specific regulatory information.

Finally, the within-parent analysis uses observed
parent-level means and is intended as a diagnostic rather
than a deployable prediction setting. The perturbation
experiments also evaluate predictive associations under
specific assays, not causal molecular mechanisms.
Future work should examine additional cellular contexts,
independent perturbation assays, and architectures under
matched multi-seed protocols.

\bibliography{custom}

\appendix

\appendix
\section{Extended Methods and Reproducibility Details}
\label{app:methods}

\subsection{Data construction and leakage audit}
\label{app:data-audit}

\paragraph{DeepSTARR.}
We retain the official DeepSTARR sequence partitions without reallocating
examples: 402,296 training, 40,570 validation, and 41,186 test sequences. Both
continuous log$_2$-enrichment targets are learned jointly. All eligible
training sequences are used. The experimentally measured perturbation panels
remain external throughout training and validation.

\paragraph{Human reporter-assay data.}
Adapter sequences are removed before modeling, leaving the 200-bp genomic
insert. Chromosomes 8 and 9 are assigned to validation and chromosomes 10 and
11 to test; remaining eligible autosomal and sex-chromosome sequences form the
training set. Activity sequences overlapping any measured perturbation locus
within a 1-kb buffer are excluded. We also exclude any activity sequence that
shares an exact 31-mer with an external perturbation parent on either strand.
Exact and reverse-complement-equivalent sequences spanning two activity
partitions are removed. When the same oriented sequence and cell type have
multiple measurements, their activity values are averaged. We record source
checksums, split membership, exclusion reasons, checkpoint revisions, and
configuration files for every run.

Activity measurements and fold assignments are taken from the library-design and fold-assignment supplementary tables (S3 and S6) of \citet{agarwal2025massively}, available on Zenodo (doi:10.5281/zenodo.8219231). Saturation-mutagenesis measurements are from \citet{siraj2026functional}, available on Zenodo (doi:10.5281/zenodo.15297965). We use the 128 published final elements, giving 281 parent backgrounds and 168,558 verified single-substitution pairs per cell type, grouped into 128 genomic loci. A mutation effect is $\log_2\mathrm{FC}$(mutant) $-$ $\log_2\mathrm{FC}$(measured m0 parent) in the same cell type; these are raw effects, not the shrunken estimates of the original study. A mutant is kept only if it differs from its parent at exactly one position, matching the annotated mutation coordinate; no valid mutant failed this check. Parent intervals were lifted from hg19 to hg38, keeping unique mappings only. Standard errors are those released with the data. Table~\ref{tab:filters} gives the activity counts after each filter. After merging cell types, the train, validation, and test partitions contain 124,431, 12,527, and 14,660 unique sequences.

\begin{table}[h]
\centering
\small
\resizebox{\columnwidth}{!}{%
\begin{tabular}{lrr}
\toprule
Step & HepG2 & K562 \\
\midrule
Activity rows retained & 61,335 & 98,068 \\
Removed: within 1 kb of a perturbation locus & 25 & 31 \\
Removed: shared 31-mer with a perturbation parent & 88 & 220 \\
Removed: invalid coordinate, sequence, or activity & 15 & 13 \\
Training targets & 50,637 & 80,370 \\
\bottomrule
\end{tabular}}
\caption{Human activity data after each filtering step.}
\label{tab:filters}
\end{table}
\subsection{Frozen representations and auxiliary controls}

Token representations are mean-pooled over non-padding sequence tokens. The
anchor layer and multilayer neighborhood are fixed using the activity
training and validation data and remain unchanged for perturbation testing.
For reverse-complement evaluation, a sequence and its reverse complement are
encoded separately and their pooled vectors are averaged before fitting the
readout.

The primary sequence descriptor contains normalized counts of all directional
5-mers. A 4-mer descriptor is evaluated as a sensitivity analysis. The
principal hybrid concatenates the reverse-complement-averaged multilayer
representation and 5-mer vector. Each feature block is standardized using
training-set statistics only. We evaluate MLP hidden widths of 128 and 512 and
select between them using validation performance. Linear readouts, individual
layer representations, sequence-only 4-mer and 5-mer controls, and hybrid
variants appear in the supplementary result tables.

For multi-layer evidence scaling (MLES), each layer block receives a
nonnegative weight derived solely from its association with activity targets
in the training data. We normalize these weights to sum to one before
combining layer blocks. Neither perturbation measurements nor test labels are
used to estimate the weights. MLES is an auxiliary frozen control rather than
the primary comparator because its advantage over the simpler concatenated
hybrid is not consistent across biological endpoints.

\subsection{Adaptation and checkpoint selection}

DNABERT-2 and NT-100M use their released tokenizers and recorded checkpoint
revisions. A two-output regression head is attached to the mean-pooled
final-layer representation, and the complete encoder is updated. For each
target, training labels are standardized using only the training-set mean and
standard deviation. Missing cell-type measurements are masked from the loss
rather than imputed. We optimize masked mean-squared error for three complete epochs (human) or up to 10 epochs with patience 3 (\textit{Drosophila}), using BF16 mixed precision except for the initial DeepSTARR runs, which use FP32. After every epoch, we calculate Pearson
correlation on the validation partition and select the checkpoint maximizing
the mean across available targets.

The matched DeepSTARR activity experiment uses one controlled run and reports
the validation-selected checkpoint on the official test set. The Drosophila
and human perturbation analyses use three independently trained seeds. For
each seed, activity validation alone determines the checkpoint; perturbation
measurements are accessed only after selection. Consequently, perturbation
performance cannot influence the epoch, readout, representation, or
hyperparameters reported for that seed.

\paragraph{Hyperparameters.} Full adaptation uses AdamW (learning rate $2\times10^{-5}$, weight decay 0.01), batch size 16 with 4 gradient-accumulation steps (effective batch 64), 6\% linear warmup followed by linear decay, and gradient clipping at 1.0. Human models train for 3 epochs in BF16. \textit{Drosophila} models train for up to 10 epochs with patience 3 (the matched DeepSTARR run selected epoch 3), in FP32 for the initial runs and BF16 for the replication seeds. Frozen readouts are MLPs with hidden width 128 or 512 (selected on validation), GELU activation, dropout 0.1, AdamW (learning rate $10^{-3}$, weight decay $10^{-4}$), batch size 1024, and up to 20 epochs with patience 3. Multilayer features use layers 8--11 of DNABERT-2 (anchor 9) and layers 15--18 of NT-100M (anchor 16). Seeds are 42, 43, and 44. Checkpoints are DNABERT-2 (a build without flash attention) and NT-100M (v2, multi-species) from Hugging Face, each pinned to a recorded commit hash.\footnote{\url{quietflamingo/dnabert2-no-flashattention} and \url{InstaDeepAI/nucleotide-transformer-v2-100m-multi-species}.}

\subsection{Perturbation construction}

For every experimental pair, the parent and mutant are processed with the
same tokenizer, orientation policy, and model checkpoint. Predicted mutation
effects are calculated directly in the original activity scale after
reversing target standardization. We apply no regression, affine calibration,
or variance matching using perturbation labels.

For within-parent evaluation, the group mean is subtracted separately from
observed and predicted effects within each parent and cell type. Parents with
multiple measured variants therefore contribute comparisons of relative
mutation severity rather than baseline enhancer strength. Since observed
group means are required, this analysis is explicitly diagnostic and is not
used to claim prospective performance on a previously unseen parent.

For the human paired analysis, only constructs with measurements in both
HepG2 and K562 are retained. Shared and differential effects are calculated
from the same set of constructs, preventing sample-composition differences
from explaining CTG. We repeat the analysis for raw and within-parent-centered
effects and against the sequence-only, simple hybrid, and MLES-based hybrid
comparators.

\subsection{Bootstrap inference and claim criteria}

The bootstrap resamples genomic loci rather than individual rows. All rows
belonging to a sampled locus are carried into a replicate together, including
overlapping constructs, variants sharing a parent, and paired HepG2/K562
measurements. For each of 2,000 replicates (5,000 for GENERATOR-v2), we recompute the endpoint
correlations for both methods, their paired difference, and CTG. We report the
2.5th and 97.5th percentiles as the 95\% confidence interval.

We assess directional replication across the three training seeds in
addition to the clustered interval for each fitted model. A claim of
preferential improvement is supported when CTG is positive across seeds and
the direction survives the within-parent and alternative-comparator checks.
We reserve stronger language for settings in which the direct clustered
interval also excludes zero. The NT-100M result is therefore described as
directionally replicated but weaker inferential evidence when one raw-effect
interval overlaps zero.

Intervals are pointwise and not corrected for multiple comparisons. The locus
bootstrap quantifies sampling uncertainty conditional on a fitted model,
whereas the three-seed summary describes variability due to optimization.
These two sources of uncertainty are reported separately. Finally, unequal
experimental reliability of the shared and differential endpoints could
contribute to CTG. Without sufficient biological replicates to estimate
endpoint-specific noise ceilings, we do not interpret CTG as proof of a
specific molecular mechanism or as evidence that sequence models cannot
represent cell-specific regulation.

\paragraph{Reliability correction.} For mutation $i$ in cell type $c$, the effect error variance is $\sigma^2_{i,c} = \mathrm{SE}^2_{\mathrm{mut}} + \mathrm{SE}^2_{\mathrm{parent}}$. Assuming independent measurement errors in HepG2 and K562, $\mathrm{Var}(e_S) = (\sigma^2_H + \sigma^2_K)/4$ and $\mathrm{Var}(e_D) = \sigma^2_H + \sigma^2_K$. Endpoint reliability is $\rho_E = 1 - \overline{\mathrm{Var}(e_E)}/\mathrm{Var}(E)$, giving $\rho_S = .846$ and $\rho_D = .491$ for raw effects, and .828 and .399 after within-parent centering. The corrected gap is
\begin{equation}
    \mathrm{CTG}^{*} = \frac{G(S)}{\sqrt{\rho_S}} - \frac{G(D)}{\sqrt{\rho_D}}.
\end{equation}
Both reliabilities are recomputed in every bootstrap replicate, so their uncertainty enters the interval. Because raw replicate measurements are not released, this is an SE-based attenuation diagnostic that depends on the independence assumption.

\subsection{Reporting scope}

The classification benchmark summary is exploratory because its published
fine-tuned/reference values are not uniformly matched to the frozen runs in
optimization and evaluation protocol. The controlled DeepSTARR comparison
supports conclusions about activity prediction under a matched setting. The
three-seed Drosophila and human experiments support conclusions about measured
perturbation effects.

\subsection{Additional backbones}
\label{app:backbones}

\paragraph{GENERATOR-v2.} We use \url{GenerTeam/GENERator-v2-eukaryote-1.2b-base}, pinned to a commit hash, with LoRA adaptation (rank 16, $\alpha = 32$, dropout 0.05, learning rate $10^{-4}$, effective batch 128, 3 epochs, seed 42). The comparator is a frozen RC + 5-mer hybrid built from the same backbone. Table~\ref{tab:generator} reports the results.

\begin{table}[h]
\centering
\small
\resizebox{\columnwidth}{!}{%
\begin{tabular}{lccc}
\toprule
Endpoint & Hybrid $r$ & Adapted $r$ & Gain [95\% CI] \\
\midrule
Mutation effect, HepG2 & .297 & .400 & +.103 [.082, .124] \\
Mutation effect, K562  & .366 & .430 & +.063 [.041, .086] \\
Shared ($S$)           & .374 & .469 & +.094 [.073, .116] \\
Difference ($D$)       & .171 & .166 & $-$.005 [$-$.026, .018] \\
\midrule
CTG, raw / within      & & & .099 [.072, .126] / .102 [.075, .127] \\
Corrected CTG, raw / within & & & .109 [.073, .144] / .116 [.081, .152] \\
\bottomrule
\end{tabular}}
\caption{GENERATOR-v2 human mutation-effect results (seed 42).}
\label{tab:generator}
\end{table}

\paragraph{HyenaDNA.} We use \url{LongSafari/hyenadna-medium-160k-seqlen-hf} (commit \texttt{7ebf717}) with its character-level tokenizer, right padding, and masked mean pooling. Because the model is small, it is fully fine-tuned in FP32 with the main protocol (AdamW, weight decay 0.01, effective batch 64, 3 epochs); the learning rate is chosen from $\{2\times10^{-5}, 10^{-4}, 6\times10^{-4}\}$ on mean validation Pearson only, and validation selected $2\times10^{-5}$ for seed 42, the same rate as the main protocol. Frozen features are the final-layer masked mean, averaged over forward and reverse-complement inputs. Across three seeds, adaptation improved activity prediction over the frozen hybrid (test $r$ .577 $\rightarrow$ .649 for HepG2 and .629 $\rightarrow$ .702 for K562, means) and the shared endpoint ($r$ .290 $\rightarrow$ .384), but not the difference endpoint ($r$ .141 $\rightarrow$ .134). Per-seed CTG values are in Table~\ref{tab:perseed}.

\subsection{Single-cell-type control}
\label{app:singlecell}

Each single-cell-type model uses the same data, splits, tokenizer, optimizer, schedule, and checkpoint selection as the joint model, but a one-output head trained only on rows labeled for its cell type (50,637 HepG2 and 80,370 K562 training targets), with validation Pearson on that cell type used for selection. Single-cell-type models reached test activity $r$ of .657--.661 (HepG2) and .719--.721 (K562). Table~\ref{tab:singlecell_seeds} gives per-seed results.

\begin{table}[h]
\centering
\small
\setlength{\tabcolsep}{4pt}
\resizebox{\columnwidth}{!}{%
\begin{tabular}{llccc}
\toprule
Mode & Seed & Single-cell CTG & Joint CTG & Joint $-$ single \\
\midrule
Raw    & 42 & .045 [.017, .070] & .075 [.039, .111] & .030 [.004, .058] \\
Raw    & 43 & .027 [.001, .054] & .054 [.026, .084] & .027 [$-$.001, .054] \\
Raw    & 44 & .052 [.023, .080] & .080 [.048, .115] & .028 [.007, .049] \\
Within & 42 & .037 [.013, .061] & .069 [.038, .098] & .031 [.007, .057] \\
Within & 43 & .022 [$-$.002, .047] & .050 [.024, .078] & .028 [.007, .049] \\
Within & 44 & .055 [.028, .081] & .075 [.047, .102] & .020 [.000, .038] \\
\bottomrule
\end{tabular}}
\caption{DNABERT-2 single-cell-type versus joint adaptation, per seed, relative to the frozen RC + 5-mer hybrid (95\% locus-clustered intervals, 2,000 replicates).}
\label{tab:singlecell_seeds}
\end{table}

\subsection{Per-seed context-transfer gaps}
\label{app:perseed}

\begin{table*}[h]
\centering
\small
\resizebox{\textwidth}{!}{%
\begin{tabular}{llcccc}
\toprule
Backbone & Seed & Raw & Within-parent & Corrected raw & Corrected within \\
\midrule
DNABERT-2    & 42 & .075 [.040, .111] & .069 [.038, .098] & .083 [.032, .130] & .070 [.023, .113] \\
DNABERT-2    & 43 & .054 [.026, .083] & .050 [.023, .078] & .057 [.015, .099] & .050 [.011, .090] \\
DNABERT-2    & 44 & .080 [.047, .113] & .075 [.047, .103] & .090 [.047, .132] & .083 [.040, .122] \\
NT-100M      & 42 & .046 [.017, .074] & .048 [.022, .073] & .059 [.022, .095] & .063 [.030, .098] \\
NT-100M      & 43 & .049 [.017, .079] & .042 [.016, .068] & .063 [.025, .099] & .055 [.023, .090] \\
NT-100M      & 44 & .024 [$-$.003, .051] & .035 [.009, .060] & .029 [$-$.004, .061] & .048 [.015, .081] \\
GENERATOR-v2 & 42 & .099 [.072, .126] & .102 [.075, .127] & .109 [.073, .144] & .116 [.081, .152] \\
HyenaDNA     & 42 & .107 [.082, .133] & .106 [.082, .131] & -- & -- \\
HyenaDNA     & 43 & .091 [.064, .121] & .092 [.065, .122] & -- & -- \\
HyenaDNA     & 44 & .101 [.069, .136] & .104 [.072, .137] & -- & -- \\
\bottomrule
\end{tabular}}
\caption{Per-seed CTG relative to each backbone's frozen RC + 5-mer hybrid, with 95\% locus-clustered intervals. The reliability correction was computed for DNABERT-2, NT-100M, and GENERATOR-v2.}
\label{tab:perseed}
\end{table*}

\end{document}